\documentclass[aps,prl,superscriptaddress,twocolumn]{revtex4}
\usepackage{environ}
\usepackage{etoolbox}
\usepackage{graphicx}
\usepackage{amssymb}
\usepackage{mathrsfs}
\usepackage{amsmath}
\usepackage{bm}
\usepackage{hyperref}
\usepackage{multirow}
\usepackage{subcaption}
\usepackage{ragged2e}
\DeclareCaptionFormat{justifiedcaption}{\justifying#1#2#3}
\usepackage{stackengine}
\usepackage{cases}
\usepackage{float}
\usepackage{xcolor,framed}
\usepackage{tikz}
\usepackage{braket}
\usepackage{pdfpages}
\usepackage{bbm}
\usepackage{mathdots}
\usepackage[export]{adjustbox}

\definecolor{cycleblue}{HTML}{1D4ED8}
\definecolor{cyclered}{HTML}{DC2626}
\tikzset{braid strand/.style={line width=1.35pt, line cap=round, line join=round},
         braid overpass/.style={preaction={draw=white,line width=3.1pt,line cap=butt}}}
\newcommand{\trefoilsymbol}{%
  \vcenter{\hbox{\begin{tikzpicture}[x=.38em,y=.38em,braid strand]
    \draw[cycleblue] plot[smooth cycle,domain=0:357,samples=120] ({sin(\x)+2*sin(2*\x)},{2*cos(2*\x)-cos(\x)});
    \foreach \angleoffset in {0,120,240}{
      \draw[cycleblue,braid overpass] plot[smooth,domain=\angleoffset+95:\angleoffset+114,samples=10] ({sin(\x)+2*sin(2*\x)},{2*cos(2*\x)-cos(\x)});
    }
  \end{tikzpicture}}}}
\newcommand{\hopfsymbol}{%
  \vcenter{\hbox{\begin{tikzpicture}[x=.94em,y=.94em,braid strand]
    \draw[cycleblue] (-.62,0) circle[radius=1];
    \draw[cyclered,braid overpass] (.62,0) circle[radius=1];
    \draw[cycleblue,braid overpass] (-.62,0) ++(29:1) arc[start angle=29,end angle=76,radius=1];
  \end{tikzpicture}}}}

\newlength{\myl}
\let\origequation=\equation
\let\origendequation=\endequation

\RenewEnviron{equation}{
\settowidth{\myl}{$\BODY$}%
\origequation
\ifdimcomp{\the\linewidth}{>}{\the\myl}
{\ensuremath{\BODY}}%
{\resizebox{1.00\linewidth}{!}{\ensuremath{\BODY}}}%
 \origendequation
}%
\begin{document}
\title{Braiding-resolved Exceptional Points and Phase Rigidity}
\author{Shang-En Xie}
\affiliation{School of Physics, State Key Laboratory of Optoelectronic Materials and Technologies, and Guangdong Provincial Key Laboratory of Magnetoelectric Physics and Devices, Sun Yat-sen University, Guangzhou, China}

\author{Peng Ye}
\email{yepeng5@mail.sysu.edu.cn}
\affiliation{School of Physics, State Key Laboratory of Optoelectronic Materials and Technologies, and Guangdong Provincial Key Laboratory of Magnetoelectric Physics and Devices, Sun Yat-sen University, Guangzhou, China}

\author{Yao Zhou}
\email{zhouyaode1@gmail.com}
\affiliation{School of Physics, State Key Laboratory of Optoelectronic Materials and Technologies, and Guangdong Provincial Key Laboratory of Magnetoelectric Physics and Devices, Sun Yat-sen University, Guangzhou, China}
\affiliation{Department of Physics and HK Institute of Quantum Science \& Technology, The University of Hong Kong, Hong Kong, China}
\date{\today}

\begin{abstract}
Exceptional points (EPs), spectral singularities unique to non-Hermitian systems, can give rise to nontrivial eigenvalue braiding, whose signatures in local physical observables remain largely unexplored. Here, we reveal that the global topology of eigenvalue braids manifests itself in the critical exponents of phase rigidity near EPs. Focusing on EPs with a single Jordan block, we develop a unified framework for predicting these exponents from Puiseux expansions of the eigenvalues. Under a local holomorphy condition, all branches within each cycle of the eigenvalue braid share the same exponent, yet different cycles at the same EP can exhibit distinct exponents. We further prove that braid topology uniquely determines these exponents through the writhe of each cycle and the linking numbers between cycles. As a consequence, even a flat band can have a nonzero critical exponent arising entirely from its linking numbers. Our findings bridge global spectral topology and local critical behavior near EPs, offering new insights into the physical consequences of eigenvalue braiding and opening an avenue for experimental tests of their topological robustness.

\end{abstract}

\maketitle

\emph{Introduction.}---In non-Hermitian systems, exceptional points (EPs) are spectral degeneracies of the Hamiltonian at which eigenvalues and their corresponding eigenstates coalesce\cite{BergholtzExceptional2021,BanerjeeNonHermitian2023}. Unlike conventional degeneracies in Hermitian systems, EPs give rise to distinctive phenomena such as fractional responses and chiral state transfer, motivating experimental studies across classical wave platforms and quantum systems\cite{WiersigReview2020,DingNonHermitian2022,WangNonHermitian2023}.

At an EP, eigenstate coalescence implies self-orthogonality, $\langle L_j|R_j\rangle=0$, where the left and right eigenstates of the Hamiltonian $H$ satisfy $\bra{L_j}H=E_j\bra{L_j}$ and $H\ket{R_j}=E_j\ket{R_j}$, respectively\cite{BulgakovPhase2006}. Away from the EP, phase rigidity quantifies the nonorthogonality of the corresponding left and right eigenstates and is defined as\cite{WiersigPetermann2023,SchomerusEigenvalue2024,RyuExceptional2024,MartinezAlvarezNonHermitian2018}
\begin{equation}\label{phaserig}
     r_j \equiv\frac{\lvert\langle L_j\vert R_j\rangle\rvert}{\sqrt{\langle L_j\vert L_j\rangle\langle R_j\vert R_j\rangle}}=\frac{\lvert\langle L_j\vert R_j\rangle\rvert}{\lVert L_j\rVert\,\lVert R_j\rVert},
\end{equation}
where $\lVert\cdot\rVert$ denotes the vector norm and $0\leq r_j\leq1$ by the Cauchy--Schwarz inequality. Along a fixed direction of approach, phase rigidity vanishes as $r_j\propto(\Delta k)^\eta$ for $\Delta k\to0^+$\cite{WiersigPetermann2023,XiaoAnisotropic2019,SchomerusEigenvalue2024}, where $\Delta k$ is the distance to the EP in parameter space and $\eta$ is the critical exponent. This critical scaling makes phase rigidity a powerful probe of EPs in theory and experiment\cite{JaiswalCharacterizing2023,ChenObservation2025,ChadhaUncovering2024,XiaoExperimental2023}. However, it remains unclear how the properties of an EP determine the critical exponent of phase rigidity. Indeed, even EPs of the same order can exhibit markedly different critical exponents\cite{TangExceptional2020,XiaoAnisotropic2019,JinParitytimesymmetric2018,ZhangHighorder2020,CaoObservation2024,KonigBraidprotected2023}.

\begin{figure}[t]
    \centering
    \includegraphics[width=\columnwidth,trim=0 14bp 0 0,clip]{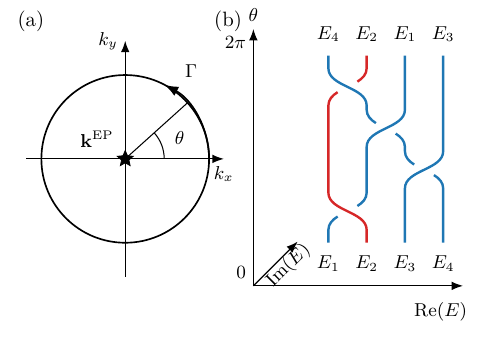}
    \caption{Schematic illustration of eigenvalue braiding and cycle decomposition around a fourth-order EP. (a) A closed loop $\Gamma$ around the EP (black star) in the $(k_x,k_y)$ plane. (b) The corresponding braid in $(\mathrm{Re}E,\mathrm{Im}E,\theta)$ space, where $\theta\in[0,2\pi]$ parametrizes $\Gamma$. The blue and red strands form the cycles $c_1$ and $c_2$, respectively. The braid has Artin word $\tau_1^{-1}\tau_3\tau_2\tau_1^{-1}$.}
 \label{fig:cycle1block}
\end{figure}

In addition to eigenstate nonorthogonality near EPs, non-Hermitian systems can exhibit nontrivial eigenvalue braiding around these points\cite{HuKnots2021,GuoExceptional2023,HuKnot2022,WojcikEigenvalue2022,WangTopological2021,LiTopological2022,FuBraiding2024,WangObserving2025,TianRealization2026,QinGlobal2026}. Geometrically, the eigenvalue branches evolve on a multisheeted Riemann surface whose sheets meet at EPs.
Along a closed loop $\Gamma$ encircling EPs in parameter space, these branches trace a braid (Fig.~\ref{fig:cycle1block}). For $N$ branches, the resulting braids are characterized by the braid group $B_N$, providing topological information beyond conventional point- and line-gap classifications\cite{WojcikHomotopy2020,LiHomotopical2021,WojcikEigenvalue2022}.
Experimentally, eigenvalue braiding has been directly visualized by reconstructing the complex energy spectra along closed loops in the parameter spaces of circuit\cite{CaoObservation2024}, optical\cite{PatilMeasuring2022,WangObservation2026,RenExperimental2026}, and acoustic\cite{ZhangObservation2023,TongObservation2025,ZhangExperimental2023} systems. However, the physical consequences of braid topology remain less well understood.

Taken together, the eigenstate coalescence and eigenvalue braiding associated with EPs raise a natural question: does braid topology impose universal constraints on the scaling of phase rigidity upon approaching an EP?

In this letter, we address this question for isolated EPs in two-dimensional non-Hermitian systems. Focusing on EPs with a single Jordan block, we first decompose the eigenvalue permutation around each EP into cycles (Fig.~\ref{fig:cycle1block}). We then use Puiseux expansions to develop a unified theoretical framework for predicting the critical exponents of phase rigidity near EPs with an arbitrary number of cycles. Our predictions agree closely with numerical results for six models of one- and two-cycle EPs. Under a local holomorphy condition, we show that all branches within a cycle share the same critical exponent $\eta$. Remarkably, this exponent can vary from one cycle to another at the same EP. Furthermore, we decompose $\eta$ into an intracycle contribution $\eta_{\mathrm{s}}$ and an intercycle contribution $\eta_{\mathrm{d}}$. More importantly, we derive exact expressions for $\eta_{\mathrm{s}}$ and $\eta_{\mathrm{d}}$ in terms of the braid writhe of each cycle and its linking numbers with the other cycles, respectively. This previously unreported relation can be schematically expressed as
\[
  \eta = \eta_{\mathrm{s}}\!\left(\trefoilsymbol\right)
       + \eta_{\mathrm{d}}\!\left(\hopfsymbol\right).
\]
This relation allows us to predict the critical exponents of phase rigidity solely from the topology of eigenvalue braids. Our results thus reveal that global spectral topology governs the local critical behavior of eigenstates near EPs.

\emph{Braiding-resolved EPs and notation.}---
EPs are commonly distinguished by their order and Jordan block structure. To elucidate how eigenvalue braid topology constrains the scaling of phase rigidity, we first introduce braiding-resolved EPs and the associated notation. Consider a two-dimensional non-Hermitian system with a Hamiltonian $H(\mathbf{k})$ ($\mathbf{k}=(k_x,k_y)$) and an isolated fourth-order EP at $(\mathbf{k}^{\mathrm{EP}},E_{\mathrm{EP}})$ with a single Jordan block. Encircling the EP along the closed loop $\Gamma$ in Fig.~\ref{fig:cycle1block}(a) generates the nontrivial four-strand eigenvalue braid in Fig.~\ref{fig:cycle1block}(b).

Successive traversals of $\Gamma$ give $E_1\to E_3\to E_4\to E_1$ [Fig.~\ref{fig:cycle1block}(b)]. These three blue branches form a cycle $c_1$ of length $M^{c_1}=3$. The red branch returns to $E_2$ after one turn, forming a cycle $c_2$ of length $M^{c_2}=1$. Together, $c_1$ and $c_2$ give the disjoint-cycle decomposition of the eigenvalue permutation $\mathcal P$ induced by one traversal of $\Gamma$. For an EP of arbitrary order $N_0$, the permutation $\mathcal P$ of its coalescing eigenvalue branches likewise decomposes into disjoint cycles $c_i$, whose lengths $M^{c_i}$ satisfy $\sum_i M^{c_i}=N_0$. We call EPs distinguished by their cycle decomposition and associated eigenvalue braid topology \emph{braiding-resolved EPs}.

Along a fixed direction, we describe the eigenvalue branches that coalesce at $E_{\mathrm{EP}}$ using local Puiseux expansions about $\mathbf{k}^{\mathrm{EP}}$\cite{SeyranianMultiparameter2003,WallSingular2004,PoteauxGood2012,MandalPuiseux2026}. Unlike Taylor expansions, which contain only nonnegative integer powers of the expansion parameter, Puiseux expansions allow fractional powers. To relate these expansions to eigenvalue braiding, we impose a local holomorphy condition. We require that all coefficients of the characteristic polynomial be holomorphic in $z=(k_x-k_x^{\mathrm{EP}})+i(k_y-k_y^{\mathrm{EP}})$ near the EP. This condition ensures that analytic continuation of the radial Puiseux expansions reproduces the physical eigenvalue braid. We therefore approach the EP from the positive $k_x$ side, keeping $k_y=k_y^{\mathrm{EP}}$ and taking $\Delta k=k_x-k_x^{\mathrm{EP}}\to0^+$. Along this direction, a representative branch in cycle $c_i$ admits an asymptotic expansion in increasing powers of $\Delta k$:
\[
    \Delta E^{c_i}(\Delta k)\sim a_1(\Delta k)^{q_1/p_1}
    +a_2(\Delta k)^{q_2/(p_1p_2)}+\cdots.
\]
Here, $\Delta E^{c_i}$ denotes the eigenvalue shift from $E_{\mathrm{EP}}$, and $a_1,a_2$ are nonzero complex coefficients for the chosen branch. We derive this expansion using the Newton polygon method described in Sec.~S2 of the Supplemental Material (SM)~\cite{SupplementalMaterial}. The pairs $(p_r,q_r)$ of coprime positive integers with $p_r>1$ are called Puiseux pairs and encode the braid topology within $c_i$\cite{WallSingular2004,BrieskornPlane1986}, while pairs of the form $(1,q)$ are called trivial pairs. These pairs are the same for all branches within $c_i$. The cycle superscripts on $a_r,p_r,q_r$ are suppressed in this example for clarity.

Meanwhile, for an EP with a single Jordan block, phase rigidity satisfies the asymptotic relation $r_j\propto\prod_{m\neq j}|\Delta E_j-\Delta E_m|\propto(\Delta k)^\eta$ as $\Delta k\to0^+$\cite{SchomerusEigenvalue2024}, where $\Delta E=E-E_{\mathrm{EP}}$ and $\eta$ is the critical exponent of phase rigidity. A detailed derivation based on the Green's function is given in Sec.~S1 of the SM. For a branch $j\in c_i$, the product over the coalescing branches splits into an intracycle factor $\prod_{m\in c_i,\,m\neq j}|\Delta E_j-\Delta E_m|\propto(\Delta k)^{\eta_{\mathrm{s}}}$ and an intercycle factor $\prod_{c_\ell\neq c_i}\prod_{m\in c_\ell}|\Delta E_j-\Delta E_m|\propto(\Delta k)^{\eta_{\mathrm{d}}}$. The Puiseux expansions determine both contributions, giving $\eta=\eta_{\mathrm{s}}+\eta_{\mathrm{d}}$. All branches within a cycle share the same critical exponent (see Sec.~S3.3 of the SM for a detailed derivation).

We illustrate these results using non-Hermitian Hamiltonians with distinct eigenvalue braids, constructed from characteristic polynomials\cite{HuKnots2021}.

\begin{figure}[t]
    \centering
    \begin{subfigure}[t]{\columnwidth}
        \centering
        \makebox[\linewidth][l]{\textbf{(a)}}\\[-2pt]
        \makebox[0.49\linewidth][c]{\scalebox{1}[0.80]{\includegraphics[width=0.49\columnwidth,valign=t]{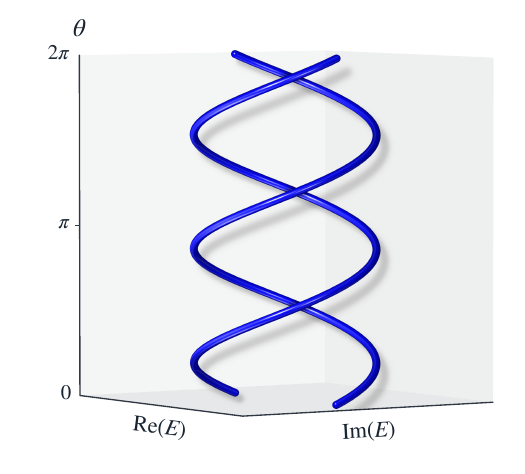}}}%
        \hfill
        \makebox[0.49\linewidth][c]{\scalebox{1}[0.80]{\includegraphics[width=0.49\columnwidth,valign=t]{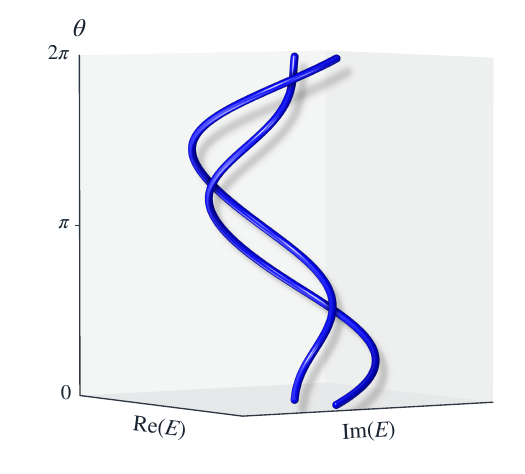}}}%
        \phantomsubcaption
        \label{3trefoil}
    \end{subfigure}
    \par\smallskip
    \begin{subfigure}[t]{\columnwidth}
        \centering
        \makebox[\linewidth][l]{\textbf{(b)}}\\
        \includegraphics[width=0.48\columnwidth,valign=t]{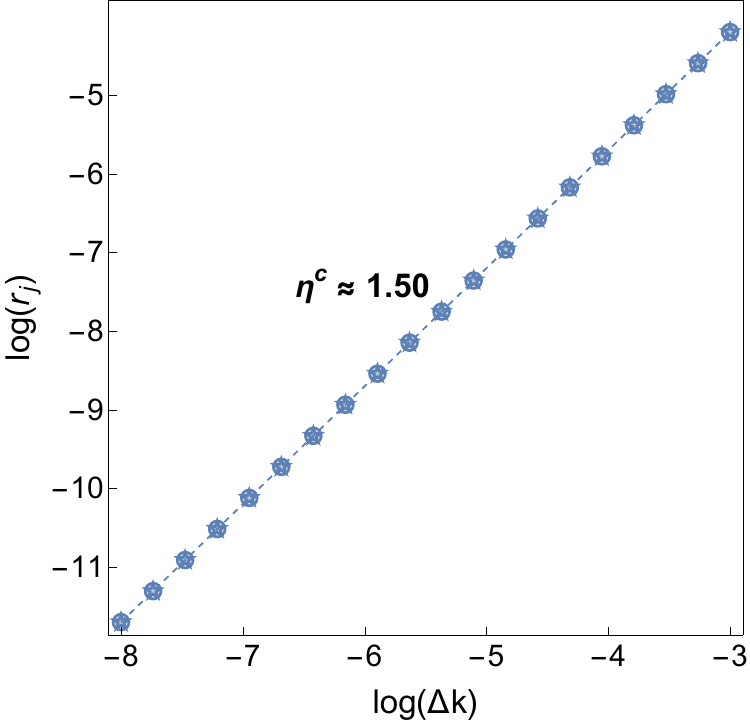}%
        \hfill
        \includegraphics[width=0.48\columnwidth,valign=t]{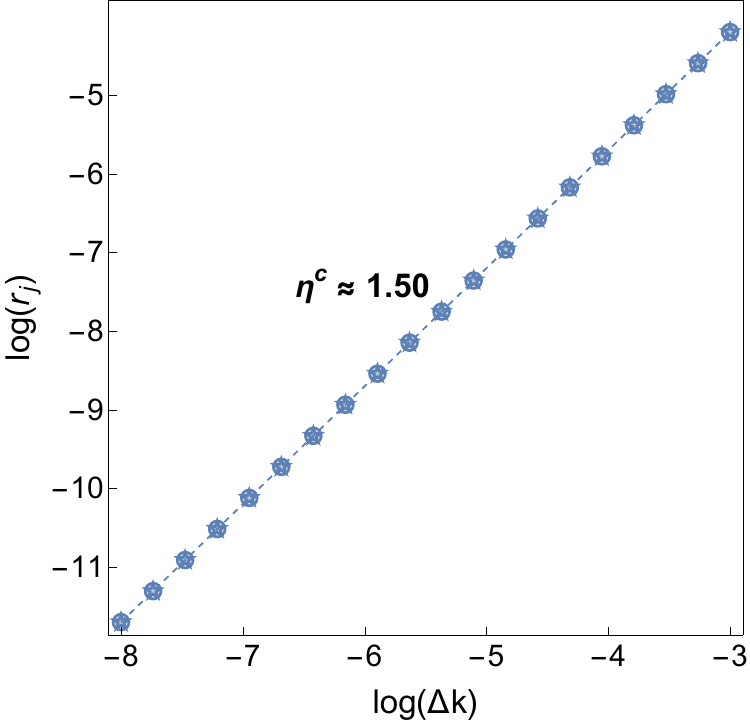}%
        \phantomsubcaption
        \label{3trefoileta}
    \end{subfigure}
    \caption{(a) Eigenvalue braids around the second-order EPs of $H_{\mathrm I}$ (left) and $H_{\mathrm{II}}$ (right). Both braids consist of a single cycle with Puiseux pair $(2,3)$ and Artin word $\tau_1^3$. Their closures are trefoil knots. (b) Numerically calculated phase rigidity for the corresponding models. Both fits yield $\eta\approx1.50$, in agreement with the theoretical prediction $\eta=3/2$.}
    \label{fig:examples}
\end{figure}

\emph{Phase rigidity of one-cycle EPs.}---We first study the scaling of phase rigidity near one-cycle EPs using continuum models. Such models can be obtained by expanding lattice Bloch Hamiltonians around individual EPs. Throughout the following discussion, we set $E_{\mathrm{EP}}=0$ and $\mathbf{k}^{\mathrm{EP}}=(0,0)$.

Consider two $2\times2$ non-Hermitian Hamiltonians
$H_{\mathrm{I}}(\mathbf{k})=\left(\begin{smallmatrix}0&z^3\\1&0\end{smallmatrix}\right)$ and $H_{\mathrm{II}}(\mathbf{k})=\left(\begin{smallmatrix}2z&z^3(1+z)^2-z^2\\1&0\end{smallmatrix}\right)$,
where $z=k_x+ik_y$. Along the $k_x$ direction, their eigenvalue shifts from $E_{\mathrm{EP}}$ are
\begin{subequations}
    \begin{align}
    \Delta E_{\mathrm{I},\pm}&=\pm\Delta k^{\frac{3}{2}},\label{trefoil1}\\
    \Delta E_{\mathrm{II},\pm}&=\Delta k\pm(\Delta k^{\frac{3}{2}}+\Delta k^{\frac{5}{2}}).\label{trefoil2}
\end{align}
\end{subequations}
Here, $\Delta E_{\mathrm{I},\pm}$ and $\Delta E_{\mathrm{II},\pm}$ are expressed as finite Puiseux expansions in $\Delta k$, with $\pm$ distinguishing the two branches of each model. Both expansions contain the Puiseux pair $(2,3)$. The expansion for $\Delta E_{\mathrm{II},\pm}$ also contains two trivial pairs, $(1,1)$ and $(1,5)$. In both models, the two branches form a single cycle and trace topologically equivalent braids described by the Artin word $\tau_1^3$ [Fig.~\ref{fig:examples}(a)].

Since each EP has only one cycle, the intracycle product reduces to $r_\pm\propto|\Delta E_+-\Delta E_-|$. Substituting Eqs.~\eqref{trefoil1} and~\eqref{trefoil2} gives $r_\pm\propto(\Delta k)^{3/2}$ for both models as $\Delta k\to0^+$. Using Eq.~\eqref{phaserig}, we numerically calculate phase rigidity. As shown in Fig.~\ref{fig:examples}(b), phase rigidity in both models is fitted to a power law with an exponent $\eta=1.5$, in agreement with the theoretical prediction. The above discussion suggests that, for an EP with a single cycle, the critical exponent of phase rigidity is determined by the Puiseux pairs, while trivial pairs leave it unchanged. For a single Puiseux pair $(p,q)$, we obtain the exact expression
\begin{equation}\label{etaintrasim}
    \eta=\eta_{\mathrm{s}}=(p-1)\frac{q}{p}.
\end{equation}
Since the EP has only one cycle, $\eta_{\mathrm{d}}=0$.

\begin{figure}[t]
    \centering
    \begin{subfigure}[t]{0.48\columnwidth}
        \centering
        \makebox[\linewidth][l]{\textbf{(a)}}\\[-2pt]
        \scalebox{1}[0.80]{\includegraphics[width=\linewidth,valign=t]{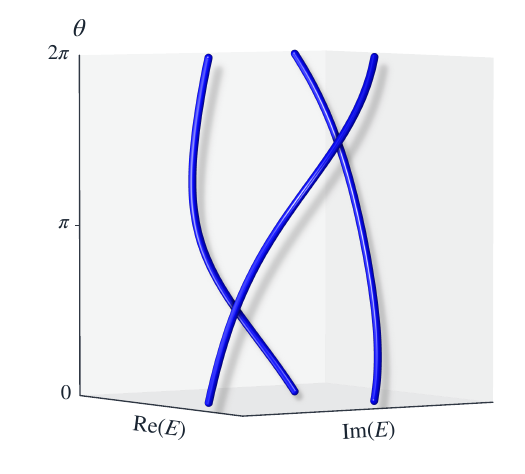}}
        \phantomsubcaption
        \label{fig:xi-braid}
    \end{subfigure}%
    \hfill
    \begin{subfigure}[t]{0.48\columnwidth}
        \centering
        \makebox[\linewidth][l]{\textbf{(b)}}\\[-2pt]
        \scalebox{1}[0.80]{\includegraphics[width=\linewidth,valign=t]{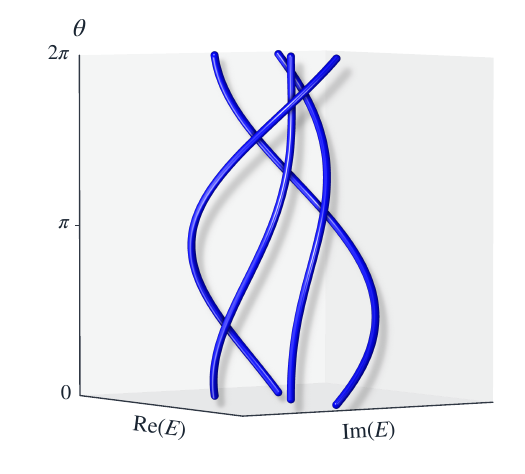}}
        \phantomsubcaption
        \label{4bandbraids}
    \end{subfigure}
    \par\smallskip
    \begin{subfigure}[t]{0.48\columnwidth}
        \centering
        \makebox[\linewidth][l]{\textbf{(c)}}\\
        \includegraphics[width=\linewidth,valign=t]{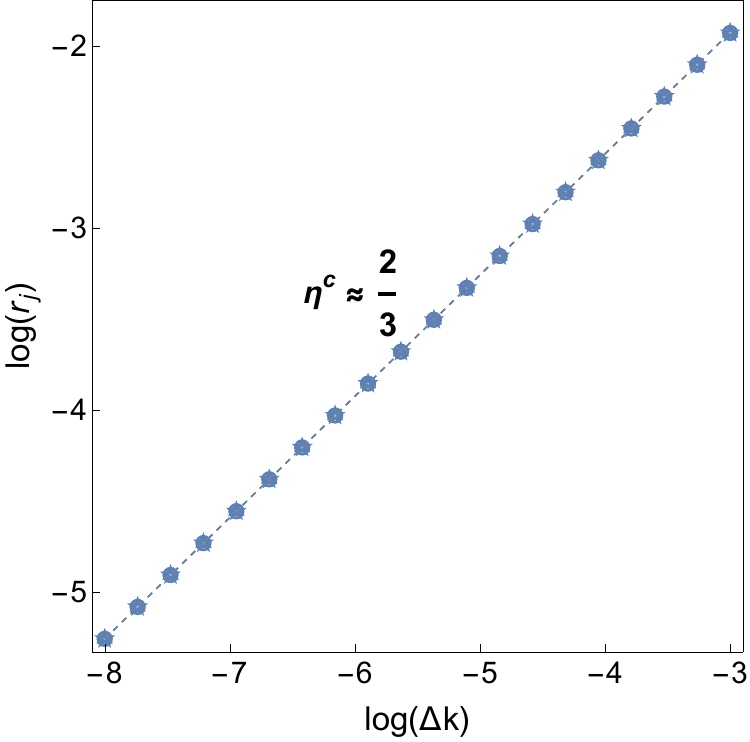}
        \phantomsubcaption
        \label{fig:xi-rigidity}
    \end{subfigure}%
    \hfill
    \begin{subfigure}[t]{0.48\columnwidth}
        \centering
        \makebox[\linewidth][l]{\textbf{(d)}}\\
        \includegraphics[width=\linewidth,valign=t]{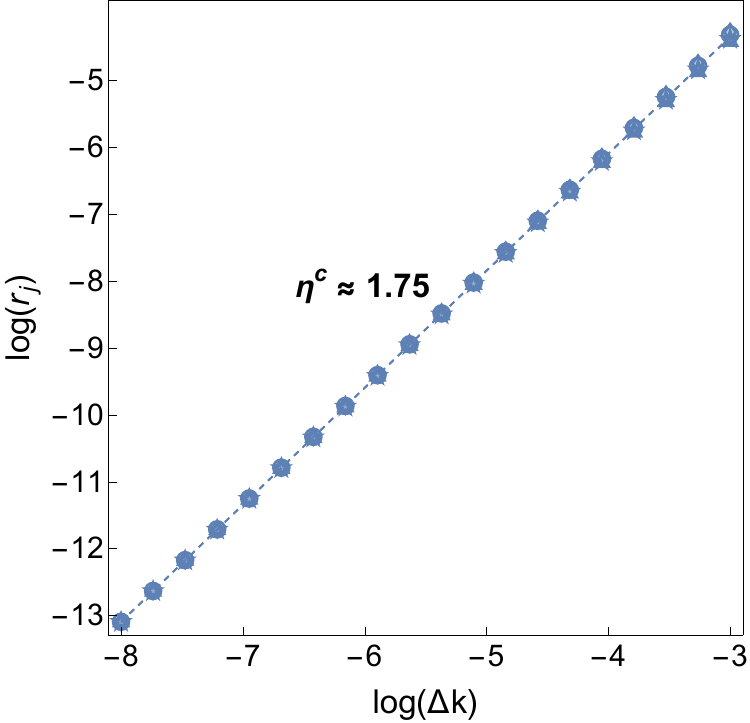}
        \phantomsubcaption
        \label{4bandeta}
    \end{subfigure}
    \caption{(a) Eigenvalue braid of the one-cycle EP in $H_{\mathrm{III}}$, with Puiseux pair $(3,1)$ and Artin word $\tau_1\tau_2$. (b) Eigenvalue braid of the one-cycle EP in $H_{\mathrm{IV}}$, with Puiseux pairs $(2,1)$ and $(2,3)$ and Artin word $\tau_1\tau_3\tau_2\tau_1\tau_2\tau_3\tau_2$. (c,d) Corresponding numerical phase rigidity with fitted exponents consistent with $\eta=2/3$ and $\eta=7/4$, respectively.}
    \label{fig:one-cycle-examples}
\end{figure}

To further verify Eq.~\eqref{etaintrasim}, we consider a more complex three-band EP model with Hamiltonian $H_{\mathrm{III}}(\mathbf{k})=\left(\begin{smallmatrix}i\sqrt{2}&-1&0\\-1&iz&-1\\0&-1&-i\sqrt{2}\end{smallmatrix}\right)$. Along the $k_x$ direction, its eigenvalue shifts are
\begin{equation}\label{eq:science-xi-expansion}
    \Delta E_{\mathrm{III},l}=(2i)^{1/3}e^{2\pi il/3}\Delta k^{1/3}+\frac{i}{3}\Delta k+O(\Delta k^{5/3}).
\end{equation}
Here, $l=0,1,2$ labels the three eigenvalue branches. Equation~\eqref{eq:science-xi-expansion} gives the first two nonzero terms of an infinite Puiseux series. Only the leading term contributes a nontrivial Puiseux pair, $(3,1)$. The resulting braid is described by the Artin word $\tau_1\tau_2$ [Fig.~\ref{fig:one-cycle-examples}(a)]. Since the leading coefficients differ among the three branches, Eq.~\eqref{etaintrasim} gives $\eta=2/3$, in agreement with the numerical results in Fig.~\ref{fig:one-cycle-examples}(c) and the value reported in Ref.~\cite{TangExceptional2020}.

Finally, we examine the critical exponent of phase rigidity for an EP with two nontrivial Puiseux pairs, using the Hamiltonian $H_{\mathrm{IV}}(\mathbf{k})=\left(\begin{smallmatrix}0&2z&4z^2&-z^2+z^3\\1&0&0&0\\0&1&0&0\\0&0&1&0\end{smallmatrix}\right)$. Along the $k_x$ direction, its eigenvalue shifts are
\begin{equation}\label{eq:two-pair-example-expansion}
    \Delta E_{\mathrm{IV},l}=e^{i\pi l}\Delta k^{\frac{1}{2}}+e^{\frac{i3l\pi}{2}}\Delta k^{\frac{3}{4}},\ l=0,1,2,3.
\end{equation}
The two Puiseux pairs $(p_1,q_1)=(2,1)$ and $(p_2,q_2)=(2,3)$ in this expansion give the Artin word $\tau_1\tau_3\tau_2\tau_1\tau_2\tau_3\tau_2$ for the braid in Fig.~\ref{fig:one-cycle-examples}(b), as derived in Sec.~S3.6 of the SM.

We next determine the scaling of phase rigidity from the intracycle product $r_j\propto\prod_{m\neq j}|\Delta E_{\mathrm{IV},j}-\Delta E_{\mathrm{IV},m}|$, where $j,m=0,1,2,3$. We evaluate the differences for $j=0$ using Eq.~\eqref{eq:two-pair-example-expansion}, with analogous results for the other values of $j$. For $m=1,3$, the first coefficients have the opposite sign, so the differences scale as $(\Delta k)^{1/2}$. For $m=2$, the first coefficients are equal, and the first terms cancel. The second coefficients are opposite, so this difference scales as $(\Delta k)^{3/4}$. The intracycle product therefore gives $\eta=2\cdot\frac12+\frac34=\frac74$, in agreement with the numerical fit in Fig.~\ref{fig:one-cycle-examples}(d). More generally, we apply the same analysis to a cycle with two Puiseux pairs $(p_1,q_1)$ and $(p_2,q_2)$ and obtain
\begin{equation}\label{eq:two-pair-intracycle-example}
        \eta=\eta_{\mathrm{s}}=(p_1-1)p_2\frac{q_1}{p_1}
        +(p_2-1)\frac{q_2}{p_1p_2}.
\end{equation}
The derivation follows from the general counting argument in the End Matter.

For the $M$ eigenvalue branches in a single cycle, the discriminant is $D(\mathbf{k})=\prod_{j<m}(E_j-E_m)^2$.
Its phase winding along a small loop $\Gamma$ encircling the EP once defines the discriminant number\cite{ZhangSymmetryProtected2023},
\begin{equation}\label{eq:cycle-discriminant-writhe}
    \mathcal D(\Gamma)=-\frac{i}{2\pi}\oint_\Gamma \mathrm{d}\mathbf{k}\cdot
        \nabla_{\mathbf{k}}\ln D(\mathbf{k}).
\end{equation}
We group the factors by branch to obtain $D(\mathbf{k})=(-1)^{M(M-1)/2}\prod_{j=1}^{M}\prod_{m\ne j}(E_j-E_m)$. For a single Jordan block, $r_j\propto\prod_{m\ne j}|E_j-E_m|$. All $M$ branches share the same exponent, so $|D|\propto\prod_{j=1}^{M}r_j\propto(\Delta k)^{M\eta_{\mathrm{s}}}$. Under the local holomorphy condition, $D$ has a zero of order $M\eta_{\mathrm{s}}$ at the EP. Its leading term thus carries the phase factor $e^{iM\eta_{\mathrm{s}}\theta}$, where $\theta$ is the polar angle along $\Gamma$. Equation~\eqref{eq:cycle-discriminant-writhe} then gives $\eta=\eta_{\mathrm{s}}=|\mathcal D(\Gamma)|/M$ (see Sec.~S4 of the SM). The discriminant number also equals the braid writhe $w$, the signed crossing count\cite{ZhangSymmetryProtected2023}. We obtain $w$ by summing the exponents in the Artin word, counting $\tau_i$ as $+1$ and $\tau_i^{-1}$ as $-1$. For $H_{\mathrm{IV}}$ [Fig.~\ref{fig:one-cycle-examples}(b)], all seven crossings have the same sign, so $|w|=7$. With $M=4$, we obtain $\eta=7/4$, in agreement with Eq.~\eqref{eq:two-pair-intracycle-example}.

\begin{figure}[t]
    \centering
    \begin{subfigure}[t]{0.48\columnwidth}
        \centering
        \makebox[\linewidth][l]{\textbf{(a)}}\\[-2pt]
        \scalebox{1}[0.80]{\includegraphics[width=\linewidth,valign=t]{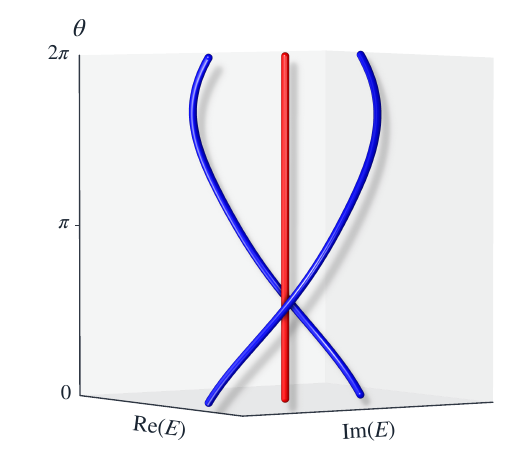}}
        \phantomsubcaption
        \label{fig:lambda-braid}
    \end{subfigure}%
    \hfill
    \begin{subfigure}[t]{0.48\columnwidth}
        \centering
        \makebox[\linewidth][l]{\textbf{(b)}}\\[-2pt]
        \scalebox{1}[0.80]{\includegraphics[width=\linewidth,valign=t]{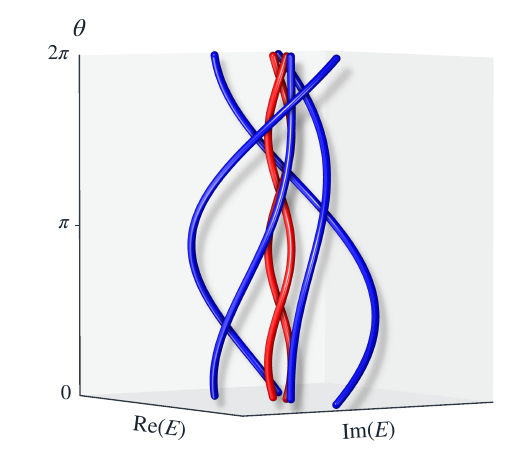}}
        \phantomsubcaption
        \label{phaC3}
    \end{subfigure}
    \par\smallskip
    \begin{subfigure}[t]{0.48\columnwidth}
        \centering
        \makebox[\linewidth][l]{\textbf{(c)}}\\
        \includegraphics[width=\linewidth,valign=t]{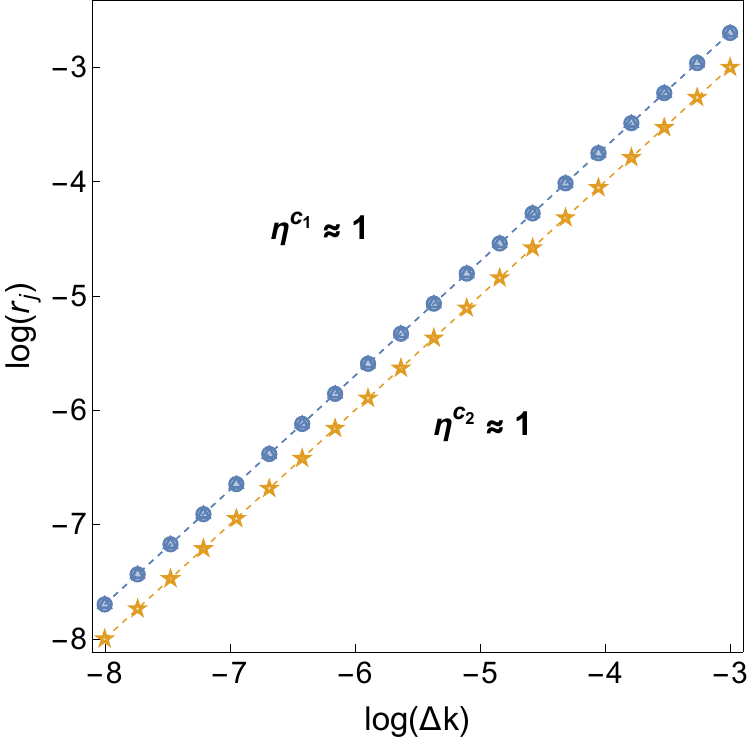}
        \phantomsubcaption
        \label{fig:lambda-rigidity}
    \end{subfigure}%
    \hfill
    \begin{subfigure}[t]{0.48\columnwidth}
        \centering
        \makebox[\linewidth][l]{\textbf{(d)}}\\
        \includegraphics[width=\linewidth,valign=t]{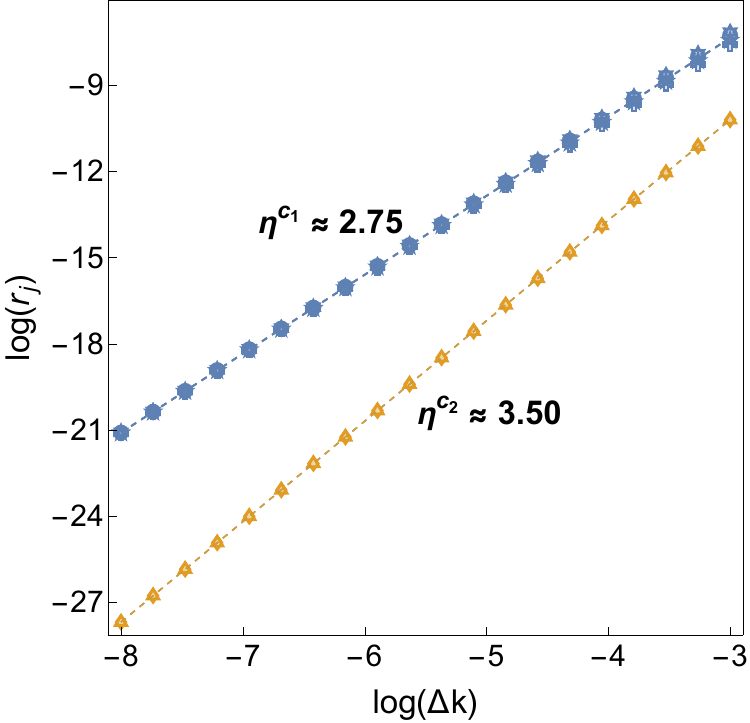}
        \phantomsubcaption
        \label{2cycleta}
    \end{subfigure}
    \caption{(a) Eigenvalue braid around the third-order EP of $H_{\mathrm V}$. The two dispersive branches form cycle $c_1$ (blue), while the flat branch forms cycle $c_2$ (red). (b) Eigenvalue braid around the sixth-order EP of $H_{\mathrm{VI}}$. The four blue strands form $c_1$ with writhe $w^{c_1}=7$, and the two red strands form $c_2$ with writhe $w^{c_2}=3$. The linking number is $L_{12}=4$. (c,d) Corresponding numerical phase rigidity. Both cycles in (c) exhibit $\eta\approx1$. In (d), the fitted exponents are $\eta^{c_1}\approx2.75$ and $\eta^{c_2}\approx3.50$, in agreement with the theoretical predictions.}
    \label{fig:two-cycle-examples}
\end{figure}

\emph{Phase rigidity of two-cycle EPs.}---For two-cycle EPs, eigenvalue differences between cycles also contribute to the critical exponent of phase rigidity. We first consider the three-band Hamiltonian $H_{\mathrm V}(\mathbf{k})=\left(\begin{smallmatrix}f(z)&-1&0\\-1&0&-1\\0&-1&-f(z)\end{smallmatrix}\right)$, with $f(z)=i\sqrt{2}(1+z)$\cite{TangExceptional2020}. Along the $k_x$ direction, its eigenvalue shifts are
\begin{equation}\label{eq:science-lambda-expansion}
    \begin{aligned}
        \Delta E_{\mathrm V,\pm}^{c_1}
        &=\pm2i(\Delta k)^{1/2}\pm\frac{i}{2}(\Delta k)^{3/2}+O((\Delta k)^{5/2}),\\
        \Delta E_{\mathrm V,0}^{c_2}&=0.
    \end{aligned}
\end{equation}
As shown in Fig.~\ref{fig:two-cycle-examples}(a), the two dispersive branches exchange after one turn around the EP and form cycle $c_1$. Their infinite Puiseux series has a single nontrivial pair $(2,1)$. The flat branch forms cycle $c_2$. The dispersive branches make a half turn about the flat branch, giving the three-strand braid $\tau_1\tau_2\tau_1$ for a counterclockwise loop.

Since all branches in $c_i$ share the same leading asymptotic form, we write $r^{c_i}$ for their phase rigidity. For $c_1$, the Puiseux pair $(2,1)$ gives $\eta_{\mathrm{s}}^{c_1}=1/2$ via Eq.~\eqref{etaintrasim}. The eigenvalue difference from the flat branch contributes $\eta_{\mathrm{d}}^{c_1}=1/2$ [Eq.~\eqref{eq:science-lambda-expansion}]. For $c_2$, the flat branch has $\eta_{\mathrm{s}}^{c_2}=0$. Its two intercycle differences give $\eta_{\mathrm{d}}^{c_2}=1$. Thus, both cycles exhibit $r^{c_i}\propto\Delta k$, although the exponent of the flat branch arises entirely from the intercycle contribution.
We calculate phase rigidity numerically using Eq.~\eqref{phaserig}. As shown in Fig.~\ref{fig:two-cycle-examples}(c), the fitted slopes for both cycles agree closely with the predicted value of $1$. The distinct intercepts reflect different scaling prefactors.

We next consider a sixth-order EP whose two cycles contain four and two branches. Its Hamiltonian $H_{\mathrm{VI}}(\mathbf{k})$ is a companion matrix with first row $(0,\,2z+z^3,\,4z^2,\,\allowbreak -z^2+z^3-2z^4,\,\allowbreak -4z^5,\,z^5-z^6)$, ones on the subdiagonal, and zeros elsewhere (see Sec.~S3.4 of the SM for the companion matrix construction). At $z=0$ the six eigenvalue branches coalesce in a single Jordan block. The characteristic polynomial factors into those of $H_{\mathrm{IV}}$ and $H_{\mathrm I}$. Along the $k_x$ direction the two factors give the finite expansions
\begin{equation}\label{eq:two-cycle-six-band-expansion}
    \begin{aligned}
        \Delta E_{\mathrm{VI},l}^{c_1}
        &=e^{i\pi l}(\Delta k)^{1/2}+e^{3\pi i l/2}(\Delta k)^{3/4},\\
        \Delta E_{\mathrm{VI},\pm}^{c_2}&=\pm(\Delta k)^{3/2}.
    \end{aligned}
\end{equation}
Here $l=0,1,2,3$ labels the four branches in $c_1$. One turn around the EP permutes these four branches cyclically and exchanges the two branches in $c_2$ [Fig.~\ref{fig:two-cycle-examples}(b)]. The expansions for $c_1$ and $c_2$ coincide with those of $H_{\mathrm{IV}}$ and $H_{\mathrm I}$, respectively [Eqs.~\eqref{eq:two-pair-example-expansion} and~\eqref{trefoil1}]. Their intracycle exponents are therefore $\eta_{\mathrm{s}}^{c_1}=7/4$ and $\eta_{\mathrm{s}}^{c_2}=3/2$.

Equation~\eqref{eq:two-cycle-six-band-expansion} shows that every eigenvalue difference between the two cycles scales as $(\Delta k)^{1/2}$. Each branch in $c_1$ has two partners in $c_2$, whereas each branch in $c_2$ has four partners in $c_1$. Adding the corresponding powers to the intracycle exponents gives $\eta^{c_1}=7/4+2(1/2)=11/4$ and $\eta^{c_2}=3/2+4(1/2)=7/2$.
The numerical phase rigidity fits give exponents of $2.75$ and $3.50$, respectively [Fig.~\ref{fig:two-cycle-examples}(d)].

We can also obtain these exponents from the eigenvalue braid. For each cycle $c_i$, we apply Eq.~\eqref{eq:cycle-discriminant-writhe} to its branches alone to obtain the discriminant number $\mathcal D^{c_i}(\Gamma)$. As in the one-cycle case, we find $\eta_{\mathrm{s}}^{c_i}=|\mathcal D^{c_i}(\Gamma)|/M^{c_i}=|w^{c_i}|/M^{c_i}$, where $w^{c_i}$ is the writhe within $c_i$.

For the intercycle contribution, we form the product $D_{12}(\mathbf{k})=\prod_{j\in c_1}\prod_{m\in c_2}(E_j-E_m)$ of the eigenvalue differences between the two cycles. Its phase winding along $\Gamma$ gives the linking number of their closures,
\begin{equation}\label{eq:two-cycle-linking-number}
    L_{12}=-\frac{i}{2\pi}\oint_\Gamma \mathrm{d}\mathbf{k}\cdot
        \nabla_{\mathbf{k}}\ln D_{12}(\mathbf{k}).
\end{equation}
The linking number equals half the signed count of crossings between the two cycles\cite{OzsvathGrid2015}. We group the factors by branch in either cycle to obtain $D_{12}=\prod_{j\in c_1}\left[\prod_{m\in c_2}(E_j-E_m)\right]=\allowbreak\prod_{m\in c_2}\left[\prod_{j\in c_1}(E_j-E_m)\right]$. For each branch in $c_i$, the product in brackets has modulus proportional to $(\Delta k)^{\eta_{\mathrm{d}}^{c_i}}$. Under the same local holomorphy condition, $D_{12}$ thus has a zero of order $M^{c_i}\eta_{\mathrm{d}}^{c_i}$. Equation~\eqref{eq:two-cycle-linking-number} then gives $\eta_{\mathrm{d}}^{c_i}=|L_{12}|/M^{c_i}$ (see Sec.~S5 of the SM). In Fig.~\ref{fig:two-cycle-examples}(b), the two cycles have writhes $7$ and $3$. The signed crossing count between them is $8$, so $L_{12}=8/2=4$. We thus obtain $\eta^{c_1}=(7+4)/4=11/4$ and $\eta^{c_2}=(3+4)/2=7/2$, in agreement with the eigenvalue expansions. Thus, linking between cycles can change the critical exponent of phase rigidity even when the eigenvalue dispersion within each cycle remains unchanged.

\emph{General results and outlook.}---We now extend our results for one- and two-cycle EPs to braiding-resolved EPs with an arbitrary number of cycles. For any branch $j\in c_i$, phase rigidity scales as $r_j\propto(\Delta k)^{\eta^{c_i}}$ as $\Delta k\to0^+$. The exponent is $\eta^{c_i}=\eta_{\mathrm{s}}^{c_i}+\eta_{\mathrm{d}}^{c_i}$, where
\begin{equation}\label{eta}
    \begin{aligned}
        \eta_{\mathrm{s}}^{c_i}
        &=M^{c_i}\sum_{r=1}^{R^{c_i}}
          \frac{(p_r^{c_i}-1)q_r^{c_i}}
               {\left(\prod_{\nu=1}^{r}p_\nu^{c_i}\right)^2},\\
        \eta_{\mathrm{d}}^{c_i}
        &=\sum_{m\notin c_i}
          \operatorname{ord}(\Delta E_j-\Delta E_m).
    \end{aligned}
\end{equation}
Here $R^{c_i}$ counts the nontrivial Puiseux pairs in $c_i$, and $M^{c_i}=\prod_{\nu=1}^{R^{c_i}}p_\nu^{c_i}$ is the cycle length. The sum over $m$ includes all branches in the other cycles of the same EP. The contact order $\operatorname{ord}(\Delta E_j-\Delta E_m)$ is the lowest power of $\Delta k$ with a nonzero coefficient in the eigenvalue difference. Under the local holomorphy condition above, the same exponent can be expressed in terms of braid topology as
\begin{equation}\label{eq:main-braid-exponent}
    \eta^{c_i}=\frac{|w^{c_i}|+\sum_{\ell\ne i}|L_{i\ell}|}{M^{c_i}},
\end{equation}
where $L_{i\ell}$ denotes the linking number between the closures of $c_i$ and $c_\ell$. We outline the derivation of Eq.~\eqref{eta} in the End Matter and derive Eq.~\eqref{eq:main-braid-exponent} in Secs.~S4 and S5 of the SM.

Using Puiseux expansions, we establish a general framework for predicting the critical exponents of phase rigidity near EPs [Eq.~\eqref{eta}]. This framework also applies to anisotropic EPs\cite{XiaoAnisotropic2019} by considering expansions along the direction of approach. Furthermore, under the local holomorphy condition, Eq.~\eqref{eq:main-braid-exponent} enables us to determine these exponents directly from the topological invariants of eigenvalue braids. Remarkably, even a flat band can exhibit nontrivial critical behavior of phase rigidity, with its critical exponent determined solely by the linking number in the two-cycle case [Figs.~\ref{fig:two-cycle-examples}(a) and~\ref{fig:two-cycle-examples}(c)].

From an experimental perspective, phase rigidity plays a central role in EP-based quantum sensing through its connection to eigenvalue sensitivity and quantum excess noise\cite{SchomerusEigenvalue2024,WiersigPetermann2023}. We therefore predict that the critical behavior of enhanced eigenvalue sensitivity and quantum noise amplification near EPs is topologically robust against perturbations that preserve the topology of eigenvalue braids.

\section{ACKNOWLEDGMENTS}
This work was in part supported by National Natural Science Foundation of China (NSFC) under Grants No.~12474149, Research Center for Magnetoelectric Physics of Guangdong Province under Grant No.~2024B0303390001, and Guangdong Provincial Key Laboratory of Magnetoelectric Physics and Devices under Grant No.~2026B1212170049.

% \bibliography{BEP1029}
\providecommand{\noopsort}[1]{}\providecommand{\singleletter}[1]{#1}%

\section*{End Matter}

\emph{Phase rigidity from Puiseux expansions.}---To derive Eq.~\eqref{eta}, we first express phase rigidity in terms of eigenvalue differences. For an $N$-band Hamiltonian $H$, let $G(E)=(EI-H)^{-1}$ be the Green's function, where $I$ is the identity matrix. At a simple eigenvalue $E_j$, the residue of $G(E)$ has Frobenius norm $1/r_j$ (see Sec.~S1.2 of the SM). Writing $G(E)=\operatorname{adj}(EI-H)/\det(EI-H)$ gives the residue as $\operatorname{adj}(E_jI-H)/\prod_{m\ne j}(E_j-E_m)$. Taking its Frobenius norm and solving for $r_j$ yields\cite{SchomerusEigenvalue2024}
\begin{equation}\label{eq:phase-rigidity-exact}
    r_j=\frac{\prod_{m\ne j}|E_j-E_m|}
              {\lVert\operatorname{adj}(E_j I-H)\rVert_{\mathrm F}}.
\end{equation}
Here, $\operatorname{adj}$ denotes the adjugate matrix and $\lVert\cdot\rVert_{\mathrm F}$ the Frobenius norm.

For an EP of order $N_0$ with a single Jordan block, $E_{\mathrm{EP}}I-H(\mathbf{k}^{\mathrm{EP}})$ has rank $N-1$ and hence a nonzero adjugate (see Sec.~S1.1.4 of the SM). As we approach the EP, the denominator in Eq.~\eqref{eq:phase-rigidity-exact} tends to a finite, nonzero limit. So does each factor involving a noncoalescing eigenvalue. Thus only differences between coalescing eigenvalues contribute to the critical exponent.

For a branch $j\in c_i$, we evaluate $\Delta E_j-\Delta E_m$ by subtracting the corresponding Puiseux expansions. After cancellation of common terms, the lowest power of $\Delta k$ with a nonzero coefficient gives the contact order $\operatorname{ord}(\Delta E_j-\Delta E_m)$. Since the absolute values of these differences multiply in Eq.~\eqref{eq:phase-rigidity-exact}, their contact orders add. We thus obtain
\begin{equation}\label{phaserigf}
    \begin{aligned}
        r_j&\propto\prod_{m\ne j}|\Delta E_j-\Delta E_m|
        \propto(\Delta k)^\eta,\\
        \eta&=\sum_{m\ne j}
        \operatorname{ord}(\Delta E_j-\Delta E_m),
    \end{aligned}
\end{equation}
where $m$ runs over the other $N_0-1$ coalescing branches. We split the sum into the intracycle contribution $\eta_{\mathrm{s}}$ from $m\in c_i$ and the intercycle contribution $\eta_{\mathrm{d}}$ from $m\notin c_i$. Under the local holomorphy condition, the branches within each cycle admit a common Puiseux expansion. Both contributions are therefore independent of the choice of branch $j\in c_i$ (see Secs.~S2.4 and S3.3 of the SM). We therefore write the common critical exponent as $\eta^{c_i}=\eta_{\mathrm{s}}^{c_i}+\eta_{\mathrm{d}}^{c_i}$.

To evaluate $\eta_{\mathrm{s}}^{c_i}$, we count the eigenvalue differences at each contact order. Within a cycle, terms associated with trivial pairs cannot distinguish branches that agree at all lower powers (see Secs.~S2 and S3.1 of the SM). For $M^{c_i}>1$, let $l=0,\ldots,M^{c_i}-1$ label successive branches in $c_i$, with $\Delta E_l^{c_i}=\Delta E_j$ for the corresponding branch $j\in c_i$. We set $P_0=1$ and $P_r=\prod_{\nu=1}^{r}p_\nu^{c_i}$. Along the positive $k_x$ direction, we define\cite{SeyranianMultiparameter2003,WallSingular2004,PoteauxGood2012,MandalPuiseux2026}
\begin{equation}\label{isofullexpand}
    \widetilde{\Delta E}_l^{c_i}(\Delta k)
    \equiv\sum_{r=1}^{R^{c_i}}b_r^{c_i} e^{2\pi i l q_r^{c_i}/P_r}(\Delta k)^{q_r^{c_i}/P_r}.
\end{equation}
Here, the tilde indicates that we retain only the characteristic terms associated with the $R^{c_i}$ nontrivial Puiseux pairs. This reduction preserves the contact orders of all intracycle eigenvalue differences. If the $\nu$th term in the full Puiseux expansion in the main text has power $q_r^{c_i}/P_r$, its coefficient on branch $l$ is $a_\nu=b_r^{c_i}e^{2\pi i l q_r^{c_i}/P_r}$, where $b_r^{c_i}\ne0$ is the corresponding coefficient on the reference branch $l=0$.

We now consider the differences $\Delta E_l^{c_i}-\Delta E_0^{c_i}$ for $l=1,\ldots,M^{c_i}-1$. By Eq.~\eqref{isofullexpand}, the first characteristic term in each difference is
\[
    b_1^{c_i}\left(e^{2\pi i l q_1^{c_i}/p_1^{c_i}}-1\right)
    (\Delta k)^{q_1^{c_i}/P_1}.
\]
Since $p_1^{c_i}$ and $q_1^{c_i}$ are coprime, this term cancels exactly when $l$ is a multiple of $P_1=p_1^{c_i}$. It survives in $M^{c_i}-M^{c_i}/P_1$ differences. By Eq.~\eqref{phaserigf}, these differences contribute $(M^{c_i}-M^{c_i}/P_1)q_1^{c_i}/P_1$ to $\eta_{\mathrm{s}}^{c_i}$.

For $R^{c_i}\ge 2$, we next consider the eigenvalue differences in which the first characteristic term cancels. Setting $l=nP_1$ with $n=1,\ldots,M^{c_i}/P_1-1$, we obtain the second characteristic term
\[
    b_2^{c_i}\left(e^{2\pi i n q_2^{c_i}/p_2^{c_i}}-1\right)
    (\Delta k)^{q_2^{c_i}/P_2}.
\]
This term cancels exactly when $n$ is a multiple of $p_2^{c_i}$, or equivalently, when $l$ is a multiple of $P_2=P_1p_2^{c_i}$. The second contribution is therefore $(M^{c_i}/P_1-M^{c_i}/P_2)q_2^{c_i}/P_2$.

In general, the first $r-1$ characteristic terms cancel if and only if $l=nP_{r-1}$, with $n=1,\ldots,M^{c_i}/P_{r-1}-1$. For these branches, the relative phase factor at power $q_r^{c_i}/P_r$ reduces to $e^{2\pi i n q_r^{c_i}/p_r^{c_i}}$. Since $p_r^{c_i}$ and $q_r^{c_i}$ are coprime, the $r$th term also cancels exactly when $l$ is a multiple of $P_r=P_{r-1}p_r^{c_i}$. Thus $M^{c_i}/P_{r-1}-M^{c_i}/P_r$ differences have contact order $q_r^{c_i}/P_r$. The $r$th characteristic term therefore contributes $(M^{c_i}/P_{r-1}-M^{c_i}/P_r)q_r^{c_i}/P_r$ to $\eta_{\mathrm{s}}^{c_i}$. Since $P_{R^{c_i}}=M^{c_i}$, this counts each of the $M^{c_i}-1$ differences exactly once. Summing over all characteristic terms gives
\begin{equation}\label{eq:derived-full-critical-exponent}
    \begin{aligned}
        \eta_{\mathrm{s}}^{c_i}
        &=\sum_{r=1}^{R^{c_i}}\left(\frac{M^{c_i}}{P_{r-1}}
          -\frac{M^{c_i}}{P_r}\right)\frac{q_r^{c_i}}{P_r}\\
        &=M^{c_i}\sum_{r=1}^{R^{c_i}}
          \frac{(p_r^{c_i}-1)q_r^{c_i}}{P_r^2}.
    \end{aligned}
\end{equation}
This is the intracycle contribution in Eq.~\eqref{eta}.

For the intercycle contribution, we consider branches $j\in c_i$ and $m\in c_\ell$ with $\ell\ne i$. A term associated with a trivial pair can have different coefficients in the two cycles and thus determine the contact order. The Newton polygon method described in Sec.~S2 of the SM yields the Puiseux expansions of $\Delta E_j$ and $\Delta E_m$ term by term. We compare the coefficients in order of increasing power, treating missing coefficients as zero. Even for infinite series, we need only expand up to the first power at which the coefficients differ. This power gives the contact order $\operatorname{ord}(\Delta E_j-\Delta E_m)$. For fixed $j\in c_i$, summing these orders over $m\notin c_i$ gives $\eta_{\mathrm{d}}^{c_i}$, completing the derivation of Eq.~\eqref{eta}.

\end{document}